\documentclass[11pt,a4paper]{article}

\usepackage{amsmath,amssymb,graphicx,cite}

\usepackage[a4paper,margin=2.2cm]{geometry}

\usepackage{hyperref}
\hypersetup{
    colorlinks=true,
    linkcolor=blue,     
    urlcolor=cyan,
    }

\usepackage{subcaption}
\begin{document}

\title{Shadows of black bounces in Einstein gravity coupled to nonlinear electrodynamics} 
\author{Ernesto F. Eiroa\thanks{e-mail: eiroa@iafe.uba.ar}, Juan M. Paez\thanks{e-mail: jmpaez@iafe.uba.ar}\\
{\small  Instituto de Astronom\'{\i}a y F\'{\i}sica del Espacio (IAFE, CONICET-UBA),}\\
{\small Ciudad Universitaria, 1428, Buenos Aires, Argentina}} 
\date{}
\maketitle

\begin{abstract}
In this article, we study photon propagation in spherically symmetric spacetimes representing black bounces within Einstein gravity coupled to nonlinear electrodynamics. The photons follow null geodesics of an effective metric due to the nonlinearities of the electromagnetic field, while the other massless particles move in null geodesics of the background geometry. We obtain the shadow radius as seen by a distant observer for photons and other massless particles in terms of the model parameters. We find significant differences between the corresponding results.
\end{abstract}

\section{Introduction}\label{sec:intro}

The trajectories of photons originating from the accretion disk or other possible sources behind a black hole are gravitationally deflected; as a consequence, there is a region in a distant observer sky from which no light arrives, commonly denominated the shadow \cite{Falcke2000}. In recent years, the Event Horizon Telescope (EHT) Collaboration presented the reconstructed images of the supermassive black holes M87* \cite{eht2019,eht2024} and Sgr A* \cite{eht2022}, located at the centers of the giant elliptical galaxy M87 and the Milky Way, respectively. The shape and size of the shadow depend on the distance and the inclination angle of the observer, as well as on the variables that define the black hole model under consideration. In the case of the Kerr vacuum solution of general relativity, these parameters are the mass and the angular momentum. Black hole images can be used as a tool for distinguishing Einstein gravity from other alternative theories. Analytical studies on black hole shadows are based on the separability of the Hamilton-Jacobi equation for photons \cite{Cunha2018,Perlick2022}. The literature contains a vast number of articles on shadows; only some representative examples can be mentioned here. These include research in Einstein theory, both in vacuum \cite{Hioki2009,Tsukamoto2014,Tsupko2017,Li2020} and incorporating fields or fluids \cite{Hioki2008,Hou2018,Konoplya2021,Heydari2022}, as well as publications in the context of modified gravity \cite{Tsukamoto2018,Wang2017,Amarilla2012,Eiroa2018,Vagnozzi2019,Lee2021,Papnoi2022, Sengo2023,Galtsov2024}. Works that consider how a plasma medium modify the shadows of astrophysical black holes have been published in the last few years \cite{Perlick2015,Perlick2017,Badia2021,Bezdekova2022,Briozzo2022,Badia2023,Perlick2024}. The effect of the plasma on the light propagation is frequency-dependent, resulting in chromatic properties of the shadow. Systems that are not completely integrable require numerical methods to determine the shadow \cite{Wang2022}; in that respect, the papers \cite{Cunha2015,Cunha2016a,Cunha2017,Bronzwaer2021,Chen2023w, Moreira2025} are illustrative examples. Some works explored how spacetimes within alternative theories of gravity can be tested with the EHT images  \cite{Vagnozzi2023,Salehi2024}. Research on the prospects for improvements in the facilities used in the observation of black hole shadows was also presented \cite{Doeleman2023,Ayzenberg2025}. 

Nonlinear electrodynamics (NLED) is a generalization of Maxwell theory in which the Lagrangian density is an arbitrary function of the scalars $F= F_{\mu\nu}F^{\mu\nu}$ and $G=\widetilde{F}_{\mu\nu}F^{\mu\nu}$, obtained from the Faraday tensor $F^{\mu\nu}$ and its dual $\widetilde{F}_{\mu\nu}$  \cite{Plebanski1970}. A representative case of NLED is the Born-Infeld (BI) theory \cite{Born1934}, proposed in 1934 to avoid the infinite self energies for charged point particles arising in Maxwell electrodynamics. General relativity (GR) coupled to BI electrodynamics admits a spherically symmetric solution that represents the gravitational field of a charged object \cite{Hoffmann1935}. However, this solution failed to be a suitable classical field model for the electron; instead, it corresponds to a charged black hole. The interest in NLED reappeared in the context of low energy string theory, in which BI type actions arise \cite{Fradkin1985,Bergshoeff1987,Tseytlin1997,Brecher1998}. In the classical regime, it has been widely studied when coupled to GR, leading to the Einstein--Born--Infeld (EBI) black hole \cite{Garcia1984} and the geon (EBIon) \cite{Demianski1986} solutions. Maxwell and BI theories are singled out among all electromagnetic theories for having electric-magnetic duality invariance \cite{Gibbons1995}. The geodesic structure of EBI black holes for massive particles, photons, and gravitons was also explored \cite{Breton2002}. Many works have analyzed different features of the EBI black hole solution, such as gravitational lensing \cite{Eiroa2006}, geodesic motion \cite{Linares2015}, scattering properties \cite{Sanchez2018}, shadows \cite{dePaula2023,Walia2024,dePaula2026}, and thermodynamics \cite{Chemissany2008,Falciano2021}. Spherically symmetric black holes in NLED coupled with Einstein gravity were studied by several authors \cite{Gibbons1995,Wiltshire1988,Oliveira1994,Ayon-Beato1998,Perez-Bergliaffa2000,Bronnikov2001,Burinskii2002,Stefanov2007,Guerrero2020,Amirabi2021}. It is well known that the trajectories of photons in curved spacetimes within BI electrodynamics are not null geodesics of the background metric \cite{Plebanski1970}; instead, they follow null geodesics of an effective geometry. The concept of effective metrics for photons was subsequently extended to any NLED theory \cite{Gutierrez1981,Novello2000}.

Black bounces, introduced a few years ago \cite{Simpson-Visser2019}, are spacetimes that interpolate between nonsingular black holes and wormholes, depending on the values of the parameters of the specific model under study. They have a minimal surface denominated the bounce, which is hidden behind an event horizon. These objects are free of singularities because (in the spherically symmetric case) the radial function exhibits a nontrivial bouncing behavior that keeps curvature invariants bounded and they allow congruences to reexpand beyond the throat in order to ensure geodesic completeness \cite{Carballo2020,Lobo2021}. Numerous works have recently appeared on this topic \cite{Bronnikov2022,Rodrigues2023,Fabris2023,Junior2024a,Junior2024b,Pereira2025b,Lessa-Olmo2025,Alencar2025b,Rois2025}, considering different sources in Einstein gravity or in alternative gravitational theories. Rotating black bounces were obtained by using the modified Newman-Janis procedure for the Simpson-Visser geometry \cite{Mazza2021}. Black bounces have also been explored in works on gravitational lensing \cite{Islam2021,Nascimento2020,Cheng2021,Ghosh2022}, photon rings, and shadows \cite{Guerrero2021,Guo2022,Pal2023,Olmo2023,Guerrero2022,daSilva2023,Eiroa2026,Alencar2026a,Santos2026,Alencar2026b}. Related research on wormhole shadows has also appeared in recent times \cite{Gyulchev2018,Shaikh2018,Kasuya2021,Kumar2024,Zheleva2025}.

In this paper, we analyze the behavior of light in the vicinity of the spherically symmetric black bounces within NLED introduced in \cite{Alencar2025b}. We study photon trajectories by considering null geodesics of the effective metric. Then, we calculate the angular radius of the shadow in the observer sky cast by these compact objects. We compare these results with those obtained for massless particles behind photons, which follow null geodesics of the original metric. Finally, we summarize and discuss our main results. Throughout the paper, we use the $(-,+,+,+)$ signature for the spacetime metric and adopt units such that the speed of light and the gravitational constant are both set equal to 1.

\section{Effective metric for a spherically symmetric spacetime}\label{sec:eff_met}

We consider a spherically symmetric spacetime with line element of the form
\begin{equation}
    ds^2=g_{\mu\nu}dx^\mu dx^\nu=-A(r)\,dt^2 + {B(r)}^{-1}\,dr^2 + D(r)\,d\Omega^2,\label{background_metric}
\end{equation}
where $d\Omega^2=d\theta^2+\sin^2\theta\,d\varphi^2$. Following \cite{Novello2000}, for the class of NLED theories described by a Lagrangian $L\equiv L(F)$, where $F$ is the invariant
\begin{equation}
    F=F^{\mu\nu}F_{\mu\nu}\,,
\end{equation}
with $F_{\mu\nu}$ the electromagnetic field tensor, the propagation equation for field discontinuities is given by
\begin{equation}
    \left(L_F\,g^{\mu\nu}-4\,L_{FF}\,{F^\mu}_\alpha\,F^{\alpha\nu}\right)k_\mu k_\nu=0, \label{eq_novello}
\end{equation}
where $k_\mu$ is the wave four-vector, $L_F=dL/dF$, and $L_{FF}=d^2L/dF^2$. From Eq. (\ref{eq_novello}), one can define an effective metric for photon propagation in NLED,
\begin{equation}
    \tilde{g}^{\mu\nu}=L_F\,g^{\mu\nu}-4\,L_{FF}\,{F^\mu}_\alpha\,F^{\alpha\nu}\,. \label{eq:effective_metric_L_F}
\end{equation}
In the case of an electric monopole, the only nonzero components of $F_{\mu\nu}$ are $F_{tr}=-F_{rt}$, so we have
\begin{equation}
    F=F^{tr}F_{tr}+F^{rt}F_{rt}=2\,F^{tr}F_{tr}\,,
\end{equation}
and the nonzero components of the effective metric are
\begin{align}
    &\tilde{g}^{tt}=L_F\,g^{tt}-4\,L_{FF}\,{F^t}_r\,F^{rt}=-(L_F+2\,F\,L_{FF}){A(r)}^{-1}, \nonumber\\
    &\tilde{g}^{rr}=L_F\,g^{rr}-4\,L_{FF}\,{F^r}_t\,F^{tr}=(L_F+2\,F\,L_{FF}){B(r)},\nonumber\\
    &\tilde{g}^{\theta\theta}=L_F\,g^{\theta\theta}=L_F\,{D(r)}^{-1},\nonumber\\
    &\tilde{g}^{\varphi\varphi}=L_F\,g^{\varphi\varphi}=L_F\,{D(r)}^{-1}\,\sin^{-2}\theta.\label{componentes_g_eff_gral}
\end{align}
where we have used that ${F^t}_r\,F^{rt}=-g^{tt}F_{tr}\,F^{tr}=-g^{tt}F/2$ and ${F^r}_t\,F^{tr}=-g^{rr}F_{rt}\,F^{rt}=-g^{rr}F/2$.

It is important to note that NLED theories should satisfy some general principles such as unitarity and causality. The unitarity principle implies the absence of complex energy ghosts. In our notation, in terms of the Lagrangian $L(F)$ of the theory, it can be expressed as \cite{Shabad2011}
\begin{equation}\label{cond_1}
   L_F\leq0  
\end{equation}
and
\begin{equation}\label{cond_2}
     L_F+2FL_{FF}\leq 0 \, .   
\end{equation}
The causality principle refers to the fact that the group velocity of excitations over the background should be less than the speed of light. In other words, the light-cone of the spacetime metric determines the maximal speed for signals. Its violation implies the appearance of superluminal excitations (tachyons). The causality condition requires Eqs. (\ref{cond_1}) and (\ref{cond_2}), and also that \cite{Shabad2011}
\begin{equation}\label{cond_3}
    L_{FF}\geq0 \, . 
\end{equation}
For our purposes, we will require unitarity but we will relax the causality condition.

\section{Effective metric for the generalized Simpson-Visser solution}\label{sec:eff_met_GSV}

We adopt the black bounce metric proposed in \cite{Alencar2025b}, with
\begin{equation}
    A(r)=1-\frac{2m}{\sqrt{r^2+a^2}},\quad\quad B(r)=1-\frac{2m}{\sqrt{r^2+b^2}}, \quad\quad D(r)=r^2+c^2, \label{A_B_D_definitions}
\end{equation}
where $a$, $b$, and $c$ are constants, which can be taken non-negative without losing generality. The radial coordinate extends over all real numbers. The metric is non-singular at the origin; instead, there is a wormhole throat located at $r_{th}=0$. The geometry is symmetric across the throat. The Simpson-Visser black bounce \cite{Simpson-Visser2019} is recovered when $a=b=c$. The radii $r_h$ of the horizons are determined by the zeros of ${g}_{tt}$, that is
\begin{equation}
    g_{tt}(r_h)=-\left(1-\frac{2m}{\sqrt{{r_h}^2+a^2}}\right)=0,
\end{equation}
thus
\begin{align}
\label{horizon}
    r_h=\pm \sqrt{4m^2-a^2}.
\end{align}
If $a<2m$ the spacetime corresponds to a regular black hole with a horizon at each side of the origin. When $a=2m$ the only horizon coincides with the throat, i.e. $r_h=r_{th}=0$. In the case that $a>2m$ no horizons are present and the geometry describes a traversable wormhole.  

As discussed in \cite{Alencar2025b}, the metric above is solution of the theory given by the Hilbert-Einstein action in the presence of a scalar field $\phi$ and a NLED Lagrangian $L$, which reads 
\begin{equation}
    S=\int\sqrt{-g}\,d^4x\,\left[\frac{R}{2\kappa^2}+\epsilon\,g^{\mu\nu}\partial_\mu\phi\partial_\nu\phi-V(\phi)-L(F)\right]
\end{equation}
where $g$ is the determinant of the spacetime metric, $V$ is the potential for the scalar field $\phi$, and $\epsilon=+1$ for a canonical field or $\epsilon=-1$ for a phantom field. For this action the field equations are
\begin{align}
    &\nabla_\mu[L_F F^{\mu\nu}]=\frac{1}{\sqrt{-g}}\partial_\mu[\sqrt{-g}\,L_F F^{\mu\nu}]=0, \label{field_eq_1}\\
    &2\epsilon\nabla_\mu\nabla^\mu\phi=-\frac{d\,V(\phi)}{d\,\phi}, \label{field_eq_2}\\
    &G_{\mu\nu}=R_{\mu\nu}-\frac{1}{2}g_{\mu\nu}R=\kappa^2(T_{\mu\nu}^\phi+T_{\mu\nu}^{EM}),\label{field_eq_3}
\end{align}
and the stress-energy tensors for the scalar field $T_{\mu\nu}^\phi$ and the electromagnetic field $T_{\mu\nu}^{EM}$ have the form
\begin{align}
    &T_{\mu\nu}^\phi=2\epsilon\partial_\nu\phi\partial_\mu\phi-g_{\mu\nu}(\epsilon\partial^\alpha\phi\partial_\alpha\phi-V(\phi)), \\
    &T_{\mu\nu}^{EM}=g_{\mu\nu}L(F)-4\,L_F\,F_\nu^\alpha F_{\mu\alpha}\,.
\end{align}
In the case of an electric monopole, Eq. (\ref{field_eq_1}) reduces to
\begin{equation}
    \sqrt{\frac{A(r)}{B(r)}}D(r)\,L_F\,F^{rt}=q=\text{constant,}
\end{equation}
the invariant $F$ to
\begin{equation}
    F=F^{\mu\nu}F_{\mu\nu}=-2\frac{A(r)}{B(r)}(F^{tr})^2=\frac{-2\,q^2}{{D(r)}^2\,{L_F}^2},\label{eq_F}
\end{equation}
and the stress-energy tensors
\begin{align}
    &{{T^\phi}^\mu}_\nu=-\epsilon\,B(r)\,{\phi'(r)}^2\,\text{diag}(1,-1,1,1)+\delta^\mu_\nu\,V(\phi),\\
    &{{T^{EM}}^\mu}_\nu=\text{diag}\left(L+\frac{4\,q^2}{{D(r)}^2L_F},L+\frac{4\,q^2}{{D(r)}^2L_F},L,L\right).
\end{align}
The expressions of $\phi(r)$ and $L_F(r)$ can be obtained from the relations
\begin{align}
    &{G^r}_r-{G^t}_t=\kappa^2\left({{T^\phi}^r}_r-{{T^\phi}^t}_t\right)=2\,\kappa^2\epsilon\,B(r)\,{\phi'(r)}^2\,,\label{rel_einst_1}\\
    &{G^\theta}_\theta-{G^t}_t=\kappa^2\left({{T^{EM}}^\theta}_\theta-{{T^{EM}}^t}_t\right)=-\kappa^2\frac{4\,q^2}{{D(r)}^2L_F}\,.\label{rel_einst_2}
\end{align}
The potential $V(\phi)$ can be obtained from Eq. (\ref{field_eq_2}), that results
\begin{equation}
    V'(r)=-\frac{2\epsilon}{D(r)}\sqrt{\frac{B(r)}{A(r)}}\,\phi'(r)\partial_r\left(\sqrt{A(r)B(r)}\,D(r)\phi'(r)\right).\label{eq_pot}
\end{equation}
Finally, the NLED Lagrangian can be found from the relation
\begin{equation}
    {G^r}_r+{G^t}_t=\kappa^2\left({{T^{EM}}^r}_r+{{T^{EM}}^t}_t\right)=2\kappa^2\left(L+\frac{4\,q^2}{{D(r)}^2L_F}+V\right).\label{rel_einst_3}
\end{equation}
The general scenario with arbitrary $a$, $b$, and $c$ is algebraically cumbersome, so we consider in detail the more relevant particular cases.

\subsection{Case \texorpdfstring{$a=b$}{a=b}}

As in \cite{Alencar2025b} we will focus on the case $a=b$ (i. e. $A(r)=B(r)$). It is easy to see that Eqs. (\ref{rel_einst_1}), (\ref{rel_einst_2}), and (\ref{rel_einst_3}) read
\begin{align}
    \frac{-2\,c^2(-2m+\sqrt{r^2+a^2})}{\sqrt{r^2+a^2}(r^2+c^2)^2}&=2\,\kappa^2\epsilon\,{\phi'(r)}^2\frac{\sqrt{r^2+a^2}-2m}{\sqrt{r^2+a^2}},\\
    \frac{m[a^2(2a^2+c^2)+r^2(5a^2-2c^2)]}{(r^2+a^2)^{5/2}(r^2+c^2)}&=-\frac{4\,\kappa^2q^2}{(r^2+c^2)^2L_F}, \\
    \frac{-4\,a^2\,m}{(r^2+a^2)^{3/2}(r^2+c^2)}&=2\kappa^2\left(L(r)+\frac{4\,q^2}{(r^2+c^2)^2L_F(r)}+V(r)\right),
\end{align}
so we obtain
\begin{align}
    \phi'(r)&=\frac{c}{\kappa(r^2+c^2)\sqrt{-\epsilon}},\label{eq_phi_prima}\\
    L_F&=\frac{-4\,\kappa^2q^2\,(r^2+a^2)^{5/2}}{m(r^2+c^2)[a^2(2a^2+c^2)+r^2(5a^2-2c^2)]},\label{eq_L_F} \\
    L(r)&=-\frac{2\,a^2\,m}{\kappa^2(r^2+a^2)^{3/2}(r^2+c^2)}+\frac{m[a^2(2a^2+c^2)+r^2(5a^2-2c^2)]}{\kappa^2(r^2+a^2)^{5/2}(r^2+c^2)}-V(r), \label{eq_L_r}
\end{align}
which requires $\phi$ to be a phantom field ($\epsilon=-1$). Note that demanding the condition in Eq. (\ref{cond_1}) for the whole spacetime, results in
\begin{equation}
    5a^2\geq2c^2,\label{cond_parameters}
\end{equation}
which is necessary for unitarity in the NLED theory.

Now using Eq. (\ref{eq_phi_prima}) into Eq. (\ref{eq_pot}) we have
\begin{equation}
    V'(r)=-\frac{2\,\epsilon\,c}{(r^2+c^2)^2\kappa\sqrt{-\epsilon}}\frac{\partial}{\partial r}\left[\left(1-\frac{2m}{\sqrt{r^2+a^2}}\right)\frac{c}{\kappa\sqrt{-\epsilon}}\right]=\frac{4\,m\,c^2\,r}{\kappa^2(r^2+c^2)^2(r^2+a^2)^{3/2}}.\label{eq_v_prima}
\end{equation}
For $c^2>a^2$ the potential reduces to
\begin{equation}
    V(r)=\frac{-2\,m\,c^2}{\kappa^2}\left[\frac{3}{(c^2-a^2)^{5/2}}\arctan\left(\sqrt{\frac{r^2+a^2}{c^2-a^2}}\right)+\frac{r^2+a^2+2(r^2+c^2)}{(c^2-a^2)^2(r^2+c^2)\sqrt{r^2+a^2}}\right].\label{potential_c_mayorq_a}
\end{equation}
and using Eqs. (\ref{eq_L_r}) and (\ref{potential_c_mayorq_a}) we arrive to
\begin{align}
    L(r)=&-\frac{2\,a^2\,m}{(r^2+a^2)^{3/2}(r^2+c^2)\kappa^2}+\frac{m[a^2(2a^2+c^2)+r^2(5a^2-2c^2)]}{\kappa^2(r^2+a^2)^{5/2}(r^2+c^2)}\notag \\
    &+\frac{2\,m\,c^2}{\kappa^2}\left[\frac{3}{(c^2-a^2)^{5/2}}\arctan\left(\sqrt{\frac{r^2+a^2}{c^2-a^2}}\right)+\frac{r^2+a^2+2(r^2+c^2)}{(c^2-a^2)^2(r^2+c^2)\sqrt{r^2+a^2}}\right].\label{eq_L_r_c_mayorq_a}
\end{align}
On the other hand, for $c^2<a^2$, the solution to Eq. (\ref{eq_v_prima}) is
\begin{equation}
    V(r)=\frac{-2\,m\,c^2}{\kappa^2}\left[\frac{-3}{(a^2-c^2)^{5/2}}\,\text{arctanh}\left(\sqrt{\frac{r^2+a^2}{a^2-c^2}}\right)+\frac{r^2+a^2+2(r^2+c^2)}{(a^2-c^2)^2(r^2+c^2)\sqrt{r^2+a^2}}\right].\label{potential_c_menorq_a}
\end{equation}
and the Lagrangian turns out to be
\begin{align}
    L(r)=&-\frac{2\,a^2\,m}{(r^2+a^2)^{3/2}(r^2+c^2)\kappa^2}+\frac{m[a^2(2a^2+c^2)+r^2(5a^2-2c^2)]}{\kappa^2(r^2+a^2)^{5/2}(r^2+c^2)}\notag \\
    &+\frac{2\,m\,c^2}{\kappa^2}\left[\frac{-3}{(a^2-c^2)^{5/2}}\,\text{arctanh}\left(\sqrt{\frac{r^2+a^2}{a^2-c^2}}\right)+\frac{r^2+a^2+2(r^2+c^2)}{(a^2-c^2)^2(r^2+c^2)\sqrt{r^2+a^2}}\right].\label{eq_L_r_c_menorq_a}
\end{align}

In both cases we have
\begin{equation}
    \frac{dL}{dr}=\frac{-3mr[3a^2c^2+r^2(5a^2-2c^2)]}{\kappa^2(r^2+c^2)(r^2+a^2)^{7/2}}. \label{dL_dr}
\end{equation}
Observe that, for consistency, we have to recover expression (\ref{eq_L_F}) using Eqs. (\ref{eq_F}) and (\ref{dL_dr}). Indeed, from Eq. (\ref{eq_F})
\begin{equation}
    F(r)=\frac{-m^2[a^2(2a^2+c^2)+r^2(5a^2-2c^2)]^2}{8\kappa^4q^2(r^2+a^2)^5}. \label{eq_F_r}
\end{equation}
Then
\begin{equation}
    \frac{dF}{dr}=\frac{3\,m^2r[a^2(2a^2+c^2)+r^2(5a^2-2c^2)][3a^2c^2+r^2(5a^2-2c^2)]}{4q^2\kappa^4(r^2+a^2)^6},
\end{equation}
and finally we obtain
\begin{equation}
    L_F=\frac{dL}{dr}\frac{1}{dF/dr}=\frac{-4\,\kappa^2q^2\,(r^2+a^2)^{5/2}}{m(r^2+c^2)[a^2(2a^2+c^2)+r^2(5a^2-2c^2)]}, \label{eq_consistency_L_F}
\end{equation}
which coincides with Eq. (\ref{eq_L_F}).

Now, continuing with the search for the effective metric, Eq. (\ref{componentes_g_eff_gral}), we still need to find $L_{FF}$. Unfortunately, the expression for $F(r)$ from Eq. (\ref{eq_F_r}) is not invertible, so we cannot directly have $L(F)$. However, we can define the field $P^{\mu\nu}=L_F\,F^{\mu\nu}$. Hence
\begin{equation}
    P=P^{\mu\nu}P_{\mu\nu}={L_F}^2F=\frac{-2\,q^2}{(r^2+c^2)^2},\label{eq_P}
\end{equation}
which is invertible, so it allows us to obtain $L(P)$,
\begin{align}
    &\resizebox{.8\hsize}{!}{$L(P)=\frac{m}{\kappa^2}\left\{(\sqrt{-P})^{5/2}\left[\frac{-\sqrt{2}\,a^2}{q\left[\sqrt{2}\,q-\sqrt{-P}(c^2-a^2)\right]^{3/2}}+\frac{\sqrt{-P}(2a^4-4a^2c^2+2c^4)+\sqrt{2}\,q(5a^2-2c^2)}{\sqrt{2}\,q\left[\sqrt{2}\,q-\sqrt{-P}(c^2-a^2)\right]^{5/2}}\right]\right.$}\notag\\
    &\resizebox{.9\hsize}{!}{$\left.+\frac{2\,c^2}{(c^2-a^2)^2}\left[\frac{-(\sqrt{-P})^{3/2}(c^2-a^2)+3\sqrt{2}\,q(\sqrt{-P})^{1/2}}{\sqrt{2}\,q\left[\sqrt{2}\,q-\sqrt{-P}(c^2-a^2)\right]^{1/2}}+\frac{3}{\sqrt{c^2-a^2}}\arctan\left(\sqrt{\frac{\sqrt{2}\,q-\sqrt{-P}(c^2-a^2)}{\sqrt{-P}(c^2-a^2)}}\right)\right]\right\},$}
\end{align}
for $c^2>a^2$, or
\begin{align}
    &\resizebox{.8\hsize}{!}{$L(P)=\frac{m}{\kappa^2}\left\{(\sqrt{-P})^{5/2}\left[\frac{-\sqrt{2}\,a^2}{q\left[\sqrt{2}\,q-\sqrt{-P}(c^2-a^2)\right]^{3/2}}+\frac{\sqrt{-P}(2a^4-4a^2c^2+2c^4)+\sqrt{2}\,q(5a^2-2c^2)}{\sqrt{2}\,q\left[\sqrt{2}\,q-\sqrt{-P}(c^2-a^2)\right]^{5/2}}\right]\right.$}\notag\\
    &\resizebox{.9\hsize}{!}{$\left.+\frac{2\,c^2}{(c^2-a^2)^2}\left[\frac{-(\sqrt{-P})^{3/2}(c^2-a^2)+3\sqrt{2}\,q(\sqrt{-P})^{1/2}}{\sqrt{2}\,q\left[\sqrt{2}\,q-\sqrt{-P}(c^2-a^2)\right]^{1/2}}-\frac{3}{\sqrt{a^2-c^2}}\text{arctanh}\left(\sqrt{\frac{\sqrt{2}\,q+\sqrt{-P}(a^2-c^2)}{\sqrt{-P}(a^2-c^2)}}\right)\right]\right\},$}
\end{align}
for $c^2<a^2$. In both cases,
\begin{equation}
    L_P(r)=-\frac{3\,m(r^2+c^2)^2}{8\,q^2\,\kappa^2(r^2+a^2)^{7/2}}\left[3a^2c^2+r^2(5a^2-2c^2)\right]
\end{equation}
and we can write
\begin{equation}
    L_F=L_P\frac{d P}{d F}=L_P\,({L_F}^2+2\,F\,L_F\,L_{FF}),
\end{equation}
so
\begin{equation}
    L_F+2\,F\,L_{FF}=\frac{1}{L_P}=-\frac{8\,q^2\,\kappa^2(r^2+a^2)^{7/2}}{3\,m(r^2+c^2)^2\left[3a^2c^2+r^2(5a^2-2c^2)\right]}. \label{eq_1_L_p}
\end{equation}
Note that the condition in Eq. (\ref{cond_2}) automatically holds when inequality (\ref{cond_parameters}) is satisfied, so the unitarity requirement is fulfilled in the whole spacetime.

From Eq. (\ref{eq_1_L_p}) we can also obtain $L_{FF}$
\begin{align}
    L_{FF}&=\frac{1}{2F}\left[\frac{1}{L_P}-L_F\right],
\end{align}
or, more explicit,
\begin{align}
    L_{FF}=\frac{\varkappa}{2F}\left[\frac{2(r^2+a^2)}{3\left[3a^2c^2+r^2(5a^2-2c^2)\right]}-\frac{(r^2+c^2)}{a^2(2a^2+c^2)+r^2(5a^2-2c^2)}\right],
    \label{L_FF}
\end{align}
where
\begin{equation}
    \varkappa=\frac{-4\kappa^2q^2(r^2+a^2)^{5/2}}{m(r^2+c^2)^2}.
\end{equation}
Given that $\varkappa/F\geq0$, the sign of $L_{FF}$ will be given by the sign of the factor in brackets in Eq. (\ref{L_FF}), which will always be negative for some $r$-region. Therefore, this class of spacetimes always violates the causality condition (\ref{cond_3}).

Finally, Eq. (\ref{componentes_g_eff_gral}) can be written as
\begin{align}
    &\tilde{g}^{tt}=-\frac{2\varkappa(r^2+a^2)}{3\left[3a^2c^2+r^2(5a^2-2c^2)\right]}{A(r)}^{-1},\label{g_eff_1}\\
    &\tilde{g}^{rr}=\frac{2\varkappa(r^2+a^2)}{3\left[3a^2c^2+r^2(5a^2-2c^2)\right]}A(r),\label{g_eff_2}\\
    &\tilde{g}^{\theta\theta}=\frac{\varkappa(r^2+c^2)}{a^2(2a^2+c^2)+r^2(5a^2-2c^2)}{D(r)}^{-1},\label{g_eff_3}\\
    &\tilde{g}^{\varphi\varphi}=\frac{\varkappa(r^2+c^2)}{a^2(2a^2+c^2)+r^2(5a^2-2c^2)}{D(r)}^{-1}\sin^{-2}\theta,\label{g_eff_4}
\end{align}
or, ignoring the conformal factor $\varkappa/a^2$,
\begin{align}
    &\tilde{g}^{tt}=-G_1(r){A(r)}^{-1},\quad\quad\quad \tilde{g}^{rr}=G_1(r)A(r),\nonumber\\
    &\tilde{g}^{\theta\theta}=G_2(r){D(r)}^{-1},\quad\quad\quad \tilde{g}^{\varphi\varphi}=G_2(r){D(r)}^{-1}\sin^{-2}\theta,\label{g_eff_simple}
\end{align}
with
\begin{equation}
    G_1(r)=\frac{2\,a^2(r^2+a^2)}{3\left[3a^2c^2+r^2(5a^2-2c^2)\right]},\quad\quad G_2(r)=\frac{a^2(r^2+c^2)}{2a^4+a^2c^2+r^2(5a^2-2c^2)}.\label{G1_G2}
\end{equation}
Note that Eq. (\ref{cond_parameters}) implies $G_1(r)\geq0$ and $G_2(r)\geq0,$ $\forall r$, therefore the effective metric has always the same sign as the background metric.

\subsection{Special case \texorpdfstring{$a=b=c$}{a=b=c}}

When $a=b=c$, which corresponds to the Simpson-Visser black bounce, Eq. (\ref{eq_L_F}) reads
\begin{equation}
    L_F=\frac{-4\,\kappa^2\,q^2(r^2+a^2)^{3/2}}{m\,a^2(3a^2+3r^2)}=\frac{-4\,\kappa^2\,q^2\sqrt{r^2+a^2}}{3\,m\,a^2},\label{L_F_abc}
\end{equation}
and Eq. (\ref{eq_v_prima}) results in
\begin{equation}
    V'(r)=\frac{4\,m\,a^2\,r}{\kappa^2\,(r^2+a^2)^{7/2}},
\end{equation}
which leads to
\begin{equation}
    V(r)=\frac{-4\,m\,a^2}{5\,\kappa^2\,(r^2+a^2)^{5/2}}.
\end{equation}
Then, the Lagrangian became
\begin{equation}
    L(r)=\frac{-2\,a^2\,m}{\kappa^2(r^2+a^2)^{5/2}}+\frac{3\,m\,a^2}{\kappa^2(r^2+a^2)^{5/2}}+\frac{4\,m\,a^2}{5\,\kappa^2\,(r^2+a^2)^{5/2}}=\frac{9\,m\,a^2}{5\,\kappa^2\,(r^2+a^2)^{5/2}}.
\end{equation}
Observe that Eq. (\ref{eq_F}) reduces to
\begin{equation}
    F=\frac{-9\,m^2\,a^4}{8\,\kappa^4\,q^2(r^2+a^2)^3}
\end{equation}
so
\begin{equation}
    L_F=\frac{dL}{dr}\frac{1}{dF/dr}=-\frac{9\,m\,a^2\,r}{\kappa^2\,(r^2+a^2)^{7/2}}\frac{4\,\kappa^4\,q^2(r^2+a^2)^4}{27\,m^2\,a^4\,r}=\frac{-4\,\kappa^2\,q^2\sqrt{r^2+a^2}}{3\,m\,a^2},
\end{equation}
which coincides with Eq. (\ref{L_F_abc}).

Returning to the search for the effective metric, now Eq. (\ref{eq_P}) gives
\begin{equation}
    r^2+a^2=\frac{\sqrt{2}\,q}{\sqrt{-P}},
\end{equation}
and $L(P)$ takes the form
\begin{equation}
    L(P)=\frac{9\,m\,a^2\,(-P)^{5/4}}{5\,\kappa^2\,(\sqrt{2}\,q)^{5/2}},
\end{equation}
leading to
\begin{equation}
    L_P=\frac{-9\,m\,a^2\,(-P)^{1/4}}{4\,\kappa^2\,(\sqrt{2}\,q)^{5/2}}=\frac{-9\,m\,a^2}{8\,\kappa^2\,q^2\sqrt{r^2+a^2}},
\end{equation}
Finally, Eq. (\ref{componentes_g_eff_gral}) yields
\begin{align}
    \tilde{g}^{tt}=\frac{8\,\kappa^2\,q^2\sqrt{r^2+a^2}}{9\,m\,a^2}{A(r)}^{-1}, \quad\quad\quad &\tilde{g}^{rr}=\frac{-8\,\kappa^2\,q^2\sqrt{r^2+a^2}}{9\,m\,a^2}A(r),\nonumber\\
    \tilde{g}^{\theta\theta}=\frac{-4\,\kappa^2\,q^2\sqrt{r^2+a^2}}{3\,m\,a^2}{D(r)}^{-1}, \quad\quad\quad &\tilde{g}^{\varphi\varphi}=\frac{-4\,\kappa^2\,q^2\sqrt{r^2+a^2}}{3\,m\,a^2}{D(r)}^{-1}\sin^{-2}\theta, 
\end{align}
where now $D(r)=r^2+a^2$. Ignoring the conformal factor $-4\kappa^2q^2\sqrt{r^2+a^2}/(m\,a^2)$, we finally arrive to
\begin{align}
    \tilde{g}^{tt}=-\frac{2}{9}{A(r)}^{-1}, \quad\quad\quad &\tilde{g}^{rr}=\frac{2}{9}A(r),\nonumber\\
    \tilde{g}^{\theta\theta}=\frac{1}{3}{D(r)}^{-1}, \quad\quad\quad &\tilde{g}^{\varphi\varphi}=\frac{1}{3}{D(r)}^{-1}\sin^{-2}\theta,
\end{align}
which coincides with Eq. (\ref{g_eff_simple}) when setting $a=b=c$.

\subsection{Special case \texorpdfstring{$a=b$, $c=0$}{a=b, c=0}}

Now, Eq. (\ref{eq_v_prima}) is equivalent to
\begin{equation}
    V'(r)=0
\end{equation}
and we can take $V(r)\equiv\text{cte}=0$. Then, the Lagrangian takes the form
\begin{equation}
    L(r)=\frac{-2\,a^2\,m}{(r^2+a^2)^{3/2}r^2\,\kappa^2}+\frac{m(2a^4+5a^2r^2)}{\kappa^2(r^2+a^2)^{5/2}r^2}=\frac{3a^2m}{\kappa^2(r^2+a^2)^{5/2}}.
\end{equation}
Additionally, Eq. (\ref{eq_L_F}) reduces to
\begin{equation}
    L_F=\frac{-4\,\kappa^2\,q^2(r^2+a^2)^{5/2}}{m\,r^2\,a^2(2a^2+5r^2)}.\label{L_F_c_cero}
\end{equation}
Again, observe that $L_F=(dL/dr)/(dF/dr)$, and from Eq. (\ref{eq_F}) we have
\begin{equation}
    F=\frac{-m^2\,a^4(2a^2+5r^2)^2}{8\kappa^4\,q^2(r^2+a^2)^5}.
\end{equation}
Then
\begin{align}
    L_F=\frac{-15a^2m\,r}{\kappa^2(r^2+a^2)^{7/2}}\frac{4\,\kappa^4\,q^2(r^2+a^2)^6}{15m^2\,a^4\,r^3(2a^2+5r^2)}=\frac{-4\kappa^2\,q^2(r^2+a^2)^{5/2}}{m\,a^2\,r^2(2a^2+5r^2)},
\end{align}
as in Eq. (\ref{L_F_c_cero}).

Returning to the effective metric issue, here Eq. (\ref{eq_P}) reads
\begin{equation}
    P(r)=\frac{-2\,q^2}{r^4},
\end{equation}
so
\begin{equation}
    L(P)=\frac{3\,a^2\,m}{\kappa^2\left(\frac{\sqrt{2}q}{\sqrt{-P}}+a^2\right)^{5/2}},
\end{equation}
and
\begin{equation}
    L_P=\frac{-15\,a^2\,m\,r^6}{8\,\kappa^2\,q^2(r^2+a^2)^{7/2}}.
\end{equation}
This leads to
\begin{align}
    \tilde{g}^{tt}=\frac{8\,\kappa^2\,q^2(r^2+a^2)^{7/2}}{15\,a^2\,m\,r^6}{A(r)}^{-1}, \quad\quad\quad &\tilde{g}^{rr}=\frac{-8\,\kappa^2\,q^2(r^2+a^2)^{7/2}}{15\,a^2\,m\,r^6}A(r),\nonumber\\
    \tilde{g}^{\theta\theta}=\frac{-4\kappa^2\,q^2(r^2+a^2)^{5/2}}{m\,a^2\,r^2(2a^2+5r^2)}{D(r)}^{-1}, \quad\quad\quad &\tilde{g}^{\varphi\varphi}=\frac{-4\kappa^2\,q^2(r^2+a^2)^{5/2}}{m\,a^2\,r^2(2a^2+5r^2)}{D(r)}^{-1}\sin^{-2}\theta,
\end{align}
where now $D(r)=r^2$. Ignoring the conformal factor $-4\kappa^2q^2(r^2+a^2)^{5/2}/(mr^4a^2)$, we finally arrive to
\begin{align}
    \tilde{g}^{tt}=-\frac{2(r^2+a^2)}{15\,r^2}{A(r)}^{-1}, \quad\quad\quad &\tilde{g}^{rr}=\frac{2(r^2+a^2)}{15\,r^2}A(r),\nonumber\\
    \tilde{g}^{\theta\theta}=\frac{r^2}{(2a^2+5r^2)}{D(r)}^{-1}, \quad\quad\quad &\tilde{g}^{\varphi\varphi}=\frac{r^2}{(2a^2+5r^2)}{D(r)}^{-1}\sin^{-2}\theta,
\end{align}
which is the same as setting $c=0$ in Eq. (\ref{g_eff_simple}).

\subsection{Special case \texorpdfstring{$a=b$, $2c^2=5a^2$}{a=b, 2c²=5a²}}

This is a particular case among those previously analyzed, which will be revisited later, where the potential $V(\phi)$ is given by Eq. (\ref{potential_c_menorq_a}) and we find
\begin{equation}
    L_F=\frac{-8\kappa^2q^2(r^2+a^2)^{5/2}}{9\,m\,a^4 (r^2+5a^2/2)},
\end{equation}
and
\begin{equation}
    L_F+2FL_{FF}=\frac{-16q^2\kappa^2(r^2+a^2)^{7/2}}{45\,m\,a^4(r^2+5a^2/2)^2}.
\end{equation}
Hence, ignoring the conformal factor $-4\kappa^2q^2(r^2+a^2)^{5/2}/(ma^2(r^2+5a^2/2)^2)$ the effective metric components reduces to
\begin{align}
    \tilde{g}^{tt}=-\frac{4(r^2+a^2)}{45\,a^2}{A(r)}^{-1},\quad\quad\quad
    &\tilde{g}^{rr}=\frac{4(r^2+a^2)}{45\,a^2}A(r),\nonumber\\
    \tilde{g}^{\theta\theta}=\frac{2(r^2+5a^2/2)}{9a^2}{D(r)}^{-1},\quad\quad\quad
    &\tilde{g}^{\varphi\varphi}=\frac{2(r^2+5a^2/2)}{9a^2}{D(r)}^{-1}\sin^{-2}\theta.
\end{align}
In other words, the functions $G_1(r)$ and $G_2(r)$ simplifies to
\begin{equation}
    G_1(r)=\frac{4(r^2+a^2)}{45a^2},\quad\quad G_2(r)=\frac{2(r^2+5a^2/2)}{9a^2}.\label{G1G2_c2_5_2_a2}
\end{equation}

\section{Geodesics and shadow}\label{sec:shadow_GSV}

A compact object will have a shadow when it has the capability of capture light rays coming from infinity. In such a case, an observer at a certain radius $r=r_0>0$ looking in the direction of that object will observe a dark region formed by these captured light rays, called shadow. The border of the shadow is formed by light rays that reach the limiting trajectories that separate the two possible behaviors, namely being captured or being able to escape to infinity.

With the aim of finding the shadow boundary, we consider photon trajectories in the region with $r \ge 0$, which follow geodesics of the effective metric. The Hamilton-Jacobi equation takes the form of
\begin{equation}
    \frac{\partial S}{\partial \lambda}+H=0,
    \label{hamilton_jacobi_original}
\end{equation}
where $S$ is the Jacobi action, $\lambda$ is an affine parameter and $H$ is the Hamiltonian for the propagation of light
\begin{equation}
    H=\frac{1}{2}\tilde{g}^{\mu\nu}p_\mu p_\nu.
    \label{hamiltonian}
\end{equation}
The relation between the Jacobi action and the momentum $p_\mu$ is given by
\begin{equation}
    \frac{\partial S}{\partial x^\mu}=p_\mu.
    \label{relation_p_mu_jacobi_action}
\end{equation}

Owing to the spherical symmetry of the spacetime, photon motion is restricted to a plane, allowing us to set $\theta=\pi/2$ without loss of generality. Furthermore, because the metric tensor is independent of the coordinates $t$ and $\phi$, the corresponding canonical momenta are conserved. These define the constants of motion $E=-p_t$ and $L_z=p_\phi$. Accordingly, we assume the Jacobi action to be of the form
\begin{equation}
    S=\frac{\mu^2}{2}\lambda-E\,t+L_z\,\varphi+S_r(r),
\end{equation} 
where $\mu$ is the mass of the particle. For photons $\mu=0$, so using Eqs. (\ref{hamilton_jacobi_original}) and (\ref{relation_p_mu_jacobi_action}) we arrive to
\begin{equation}
    \tilde{g}^{\mu\nu}\frac{\partial S}{\partial x^\mu}\frac{\partial S}{\partial x^\nu}=0,
\end{equation}
which reads
\begin{equation}
    \tilde{g}^{tt}E^2+\tilde{g}^{rr}\left(\frac{dS_r}{dr}\right)^2+\tilde{g}^{\varphi\varphi}{L_z}^2=0.\label{hamilton_jacobi}
\end{equation}

\subsection{Case \texorpdfstring{$a=b$}{a=b}}
Using Eq (\ref{g_eff_simple}), Eq. (\ref{hamilton_jacobi}) gives
\begin{equation}
    -\frac{E^2\,G_1(r)}{A(r)}+A(r)G_1(r)\left(\frac{dS_r}{dr}\right)^2+\frac{{L_z}^2\,G_2(r)}{D(r)}=0.
\end{equation}
In other words,
\begin{equation}
    \frac{E^2\,D(r)\,G_1(r)}{A(r)\,G_2(r)}-\frac{A(r)\,D(r)\,G_1(r)}{G_2(r)}\left(\frac{dS_r}{dr}\right)^2={L_z}^2,
\end{equation}
which implies
\begin{equation}
    S_r=\pm\int\frac{\sqrt{R}}{A(r)}dr, \label{eq_s_r}
\end{equation}
where
\begin{equation}
    R(r)=E^2-\frac{A(r)\,G_2(r)}{D(r)\,G_1(r)}{L_z}^2. \label{def_R}
\end{equation}

Using Eqs. (\ref{hamiltonian}) and (\ref{relation_p_mu_jacobi_action}) we have
\begin{equation}
    \frac{d x^\mu}{d\lambda}=\frac{\partial H}{\partial p_\mu}=\tilde{g}^{\mu\nu}p_\nu=\tilde{g}^{\mu\nu}\frac{\partial S}{\partial x^\nu}, \label{def_mom_bg}
\end{equation}
so we get
\begin{align}
    &\frac{dr}{d\lambda}=\tilde{g}^{rr}\frac{d S_r}{d r}=\pm G_1(r)A(r)\frac{\sqrt{R}}{A(r)}=\pm G_1(r)\sqrt{R},\label{eq_dr_dlambda}\\
    &\frac{d \varphi}{d \lambda}=\tilde{g}^{\varphi\varphi}\frac{\partial S}{\partial \varphi}=\frac{G_2(r)L_z}{D(r)}.\label{eq_dphi_dlambda}
\end{align}
Defining $\mathcal{R}=R/E^2$ and $\breve{\lambda}=E\,\lambda$, we obtain
\begin{align}
    &\frac{dr}{d\breve{\lambda}}=\pm G_1(r)\sqrt{\mathcal{R}},\label{eq_radial}\\
    &\frac{d\varphi}{d\breve{\lambda}}=\frac{G_2(r)\xi}{D(r)},\label{eq_phi}
\end{align}
where $\xi={L_z}/E$ and
\begin{equation}
    \mathcal{R}=1-\frac{A(r)\,G_2(r)}{D(r)\,G_1(r)}\xi^2.
\end{equation}
From Eq. (\ref{eq_radial}) we identify the effective potential of the photon trajectories as
\begin{equation}
    V_{eff}=-{G_1}^2(r)\mathcal{R}.\label{veff-R}
\end{equation}
If $a<2m$, we have an horizon and photons cannot return from the throat, so the shadow boundary will only be formed by light rays that escape from the photon sphere at $r=r_p$, defined by
\begin{equation}
    V_{eff}(r_p)=0, \quad\quad\quad V_{eff}'(r_p)=0, \quad\quad\quad V_{eff}''(r_p)<0,\label{eqs_photon_sphere}
\end{equation}
The first of Eqs. (\ref{eqs_photon_sphere}) leads to
\begin{align}
    {\xi_{cr,p}}^2=\frac{D(r_p)\,G_1(r_p)}{A(r_p)\,G_2(r_p)}.\label{eq_xi2}
\end{align}
Then, the second equation of (\ref{eqs_photon_sphere}) reads
\begin{equation}
    \left(\frac{A'(r_p)}{D(r_p)}-\frac{A(r_p)D'(r_p)}{D(r_p)^2}\right)\frac{G_2(r_p)}{G_1(r_p)}+\frac{A(r_p)}{D(r_p)}\left(\frac{{G_2}'(r_p)}{G_1(r_p)}-\frac{G_2(r_p){G_1}'(r_p)}{{G_1(r_p)}^2}\right)=0,
\end{equation}
which multiplied by a factor $D(r_p)G_1(r_p)/(A(r_p)G_2(r_p))$ gives
\begin{equation}
    \frac{A'(r_p)}{A(r_p)}-\frac{D'(r_p)}{D(r_p)}=\frac{{G_1}'(r_p)}{G_1(r_p)}-\frac{{G_2}'(r_p)}{{G_2(r_p)}}.\label{eq_r_ph}
\end{equation}
and using Eqs. (\ref{A_B_D_definitions}) and (\ref{G1_G2}), can be written as
\begin{align}
    m&[-20a^8+46a^6c^2+a^4c^4+2a^2(5a^2-2c^2)(a^2+8c^2){r_p}^2+3(5a^2-2c^2)^2{r_p}^4]\notag\\
    &=\sqrt{{r_p}^2+a^2}[-a^4(10a^4-20a^2c^2+c^4)+6a^2c^2(5a^2-2c^2){r_p}^2+(5a^2-2c^2)^2{r_p}^4],\label{eq_r_ph_explicita}
\end{align}
from which we can obtain the turning point $r_p$ and the corresponding value of $\xi_{cr,p}$ from Eq. (\ref{eq_xi2}).

However, if we are in the case $a>2m$, the spacetime has no horizons and we could also have a turning point at the throat in $r_{th}=0$ which can form the shadow border, with or without a photon sphere \cite{Eiroa2026}. In that case, the conditions on the potential are
\begin{equation}
    V_{eff}(r_{th}=0)=0, \quad\quad V_{eff}(r>0)<0. \label{eqs_throat}
\end{equation}
whose first equation leads to Eq. (\ref{eq_xi2}) but now evaluated in $r_{th}$. Since $r_{th}=0$, we find
\begin{equation}
    \frac{9(a-2m)c^2{\xi_{cr,th}}^2}{2a^3(2a^2+c^2)}-1=0,\label{veff_throat}
\end{equation}
which, for $a>2m$ and $c>0$, has the solution
\begin{equation}
    \xi_{cr,th}=\sqrt{\frac{D(r_{th})\,G_1(r_{th})}{A(r_{th})\,G_2(r_{th})}}=\sqrt{\frac{2a^3(2a^2+c^2)}{9c^2(a-2m)}}.\label{xi_throat}
\end{equation}

\begin{figure}
    \centering
    \includegraphics[width=.8\linewidth]{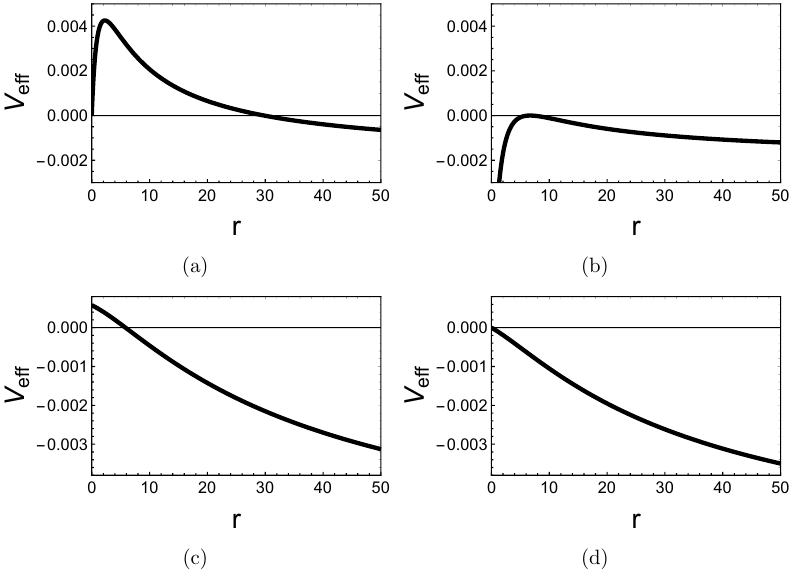}
    \begin{subfigure}{.4\linewidth}
        \phantomsubcaption
        \label{subfig:veff_ph1}
    \end{subfigure}
    \begin{subfigure}{.4\linewidth}
        \phantomsubcaption
        \label{subfig:veff_ph2}
    \end{subfigure}
    \begin{subfigure}{.4\linewidth}
        \phantomsubcaption
        \label{subfig:veff_th1}
    \end{subfigure}
    \begin{subfigure}{.4\linewidth}
        \phantomsubcaption
        \label{subfig:veff_th2}
    \end{subfigure}
    \caption{Plots of the effective potential $V_{eff}$ as function of $r$ for $m=1$ and $a=3.5$, and: (\subref{subfig:veff_ph1}) $c=2$ and $\xi=45.2569$, (\subref{subfig:veff_ph2}) $c=2$ and $\xi=32.7474$, (\subref{subfig:veff_th1}) $c=4$ and $\xi=20$ and (\subref{subfig:veff_th2}) $c=4$ and $\xi=16.0781$. In the top case ($c=2$) the shadow border is given by the photons coming from the photon sphere, and there is no turning point when the potential has a zero at the throat. In the bottom case ($c=4$), without photon sphere, the shadow border is given by photons coming from the throat.}
    \label{fig:veff}
\end{figure}

Since $V_{eff}$ is a monotonically increasing function of $\xi$ for $a>2m$ and $\lim_{r\to\infty}V_{eff}(r)<0$, the second condition in (\ref{eqs_throat}) also holds if and only if there is no $r_p$ solution of (\ref{eq_r_ph}) such that $\xi_{cr,p}(r_p)<\xi_{cr,th}$, with $\xi_{cr,p}(r_p)$ given by Eq. (\ref{eq_xi2}). Therefore, for $a>2m$, if we have a photon sphere, the shadow boundary will be formed by light rays coming from the throat if $\xi_{cr,th}<\xi_{cr,p}$ or by light rays coming from the photon sphere otherwise, as we illustrate in Fig. \ref{fig:veff}. In our case, exploring the parameter space $(a,c)$ for $a>2m$, it can be seen that when there exists a photon sphere, it always satisfies $\xi_{cr,p}(r_p)<\xi_{cr,th}$. Thereby, for $a>2m$ the shadow boundary will be formed by the photon sphere if it exists, or by the throat if there is no photon sphere.

Note that, taking $G_1=G_2=1$, Eqs. (\ref{eq_xi2}) and (\ref{eq_r_ph}) are also valid for the null-geodesic motion in the background metric (\ref{background_metric}). They can be used to describe the motion of massless test particles that do not couple to the electromagnetic field. We shall refer to these particles, such as the graviton, as other massless particles (OMLP). Thus, while photons in NLED propagate along null geodesics of the effective metric, OMLP follow null geodesics of the background spacetime metric. The radius of the unstable circular orbits of OMLP, which we denote by $r_{c,\mathrm{OMLP}}$ (this is the radius of the unstable circular orbits of those OMLP) results from
\begin{equation}
    ({r_{c,\mathrm{OMLP}}}^2+c^2)m=({r_{c,\mathrm{OMLP}}}^2+a^2)\left(\sqrt{{r_{c,\mathrm{OMLP}}}^2+a^2}-2m\right), \label{eq_r_p_OMLP}
\end{equation}
and the associated constant of motion for OMLP coming from the circular orbit
\begin{equation}
    {\xi_{cr,\mathrm{OMLP}}}^2=\frac{({r_{c,\mathrm{OMLP}}}^2+a^2)^{3/2}}{m}. \label{xi_ph_sphere_OMLP}
\end{equation}
On the other hand, OMLP coming from the throat, for cases with $a>2m$, have
\begin{equation}
    \xi_{cr,\mathrm{OMLP}}=\frac{c}{\sqrt{1-\frac{2m}{a}}}. \label{xi_throat_OMLP}
\end{equation}

In order to find the shadow boundary, we now look for the projection of the light rays on the image plane of a static observer, which is supposed to follow a timelike world line of the background metric $g_{\mu\nu}$. The local basis of the observer, located in a radial coordinate $r_0$ and latitude coordinate $\theta_0$, is described by the orthonormal tetrad
\begin{equation}
    e_{\hat{a}}=e_{\hat{a}}^\mu\partial_\mu,
\end{equation}
where
\begin{equation}
    g_{\mu\nu}e_{\hat{a}}^\mu e_{\hat{b}}^\nu=\eta_{\hat{a}\hat{b}},
\end{equation}
being $\eta_{\hat{a}\hat{b}}$ the Minkowski metric. The basis can be chosen as
\begin{align}
    &e_{\hat{t}}=\frac{1}{\sqrt{g_{tt}(r_0)}}\partial_t=\frac{1}{\sqrt{A(r_0)}}\partial_t,\\
    &e_{\hat{r}}=\frac{1}{\sqrt{g_{rr}(r_0)}}\partial_r=\sqrt{A(r_0)}\partial_r,\\
    &e_{\hat{\theta}}=\frac{1}{\sqrt{g_{\theta\theta}(r_0)}}\partial_\theta=\frac{1}{\sqrt{D(r_0)}}\partial_\theta,\\
    &e_{\hat{\phi}}=\frac{1}{\sqrt{g_{\varphi\varphi}(r_0)}}\partial_\varphi=\frac{1}{\sin\theta_0\sqrt{D(r_0)}}\partial_\varphi.
\end{align}
The components of the 4-momentum of the photon projected into the tetrads are
\begin{equation}
    p_{\hat{a}}=e_{\hat{a}}^\mu p_\mu,
\end{equation}
which implies
\begin{align}
    &p^{\hat{t}}=-p_{\hat{t}}=\frac{1}{\sqrt{g_{tt}(r_0)}}p_t=-\frac{1}{\sqrt{A(r_0)}}p_t=\frac{E}{\sqrt{A(r_0)}},\label{pp_t}\\
    &p^{\hat{r}}=p_{\hat{r}}=\frac{1}{\sqrt{g_{rr}(r_0)}}p_r=\sqrt{A(r_0)}p_r,\label{pp_r}\\
    &p^{\hat{\theta}}=p_{\hat{\theta}}=\frac{1}{\sqrt{g_{\theta\theta}(r_0)}}p_\theta=\frac{1}{\sqrt{D(r_0)}}p_\theta,\label{pp_theta}\\
    &p^{\hat{\varphi}}=p_{\hat{\varphi}}=\frac{1}{\sqrt{g_{\varphi\varphi}(r_0)}}p_\varphi=\frac{1}{\sin\theta_0\sqrt{D(r_0)}}p_\varphi=\frac{L_z}{\sin\theta_0\sqrt{D(r_0)}}.\label{pp_phi}
\end{align}
The spatial components can also be related to the angular coordinates $(\alpha,\beta)$ of a point in the observer's local sky\cite{Wang2017,Cunha2016a}
\begin{align}
    &p^{\hat{\varphi}}=|\bar{P}|\cos\alpha\sin\beta,\label{p_hat_phi}\\
    &p^{\hat{\theta}}=|\bar{P}|\sin\alpha,\label{p_hat_theta}\\
    &p^{\hat{r}}=|\bar{P}|\cos\alpha\cos\beta\label{p_hat_r},
\end{align}
where
\begin{equation}
    |\bar{P}|^2=\left(p^{\hat{r}}\right)^2+\left(p^{\hat{\theta}}\right)^2+\left(p^{\hat{\varphi}}\right)^2.
\end{equation}
The cartesian coordinates $(x,y)$ of a point in the observer's local sky are related to its angular coordinates $(\alpha,\beta)$ by\cite{Wang2017}
\begin{align}
    &x=-r_0\tan\beta=-r_0\frac{p^{\hat{\varphi}}}{p^{\hat{r}}},\\
    &y=r_0\frac{\tan\alpha}{\cos\beta}=r_0\frac{p^{\hat{\theta}}}{p^{\hat{r}}},
\end{align}
where we use the relations (\ref{pp_r}), (\ref{pp_theta}), and (\ref{pp_phi}) to relate the angular coordinates to the components of the 4-momentum projected into the tetrads.

In our case, spherical symmetry implies a circular shadow. We can obtain its radius $R_{sh}$ considering the critical trajectories on the horizontal axes for an observer on the equatorial plane ($\theta_0=\pi/2$ and $\alpha=0$)
\begin{equation}
    R_{sh}=r_0\left.\frac{p^{\hat{\varphi}}}{p^{\hat{r}}}\right|_{cr}=\left.r_0\sqrt{\frac{g_{rr}(r_0)}{g_{\varphi\varphi}(r_0)}}\frac{p_\varphi}{p_r}\right|_{cr}.
\end{equation}
Using Eq. (\ref{def_mom_bg}) we have
\begin{align}
    &p_\varphi=\frac{1}{\tilde{g}^{\varphi\varphi}}\frac{d\varphi}{d\lambda},\\
    &p_r=\frac{1}{\tilde{g}^{rr}}\frac{dr}{d\lambda},
\end{align}
therefore,
\begin{equation}
    R_{sh}=\left.r_0\frac{\tilde{g}^{\varphi\varphi}}{\tilde{g}^{rr}}\sqrt{\frac{g_{rr}}{g_{\varphi\varphi}}}\frac{d\varphi}{dr}\right|_{cr}=r_0\frac{G_1(r_0)}{G_2(r_0)}\sqrt{A(r_0)D(r_0)}\left.\frac{d\varphi}{dr}\right|_{cr}.
\end{equation}
Eqs. (\ref{eq_radial}) and (\ref{eq_phi}) leads to
\begin{equation}
    \frac{d\varphi}{dr}=\frac{G_2(r)\,\xi}{G_1(r)D(r)\sqrt{\mathcal{R}(r)}},
\end{equation}
so we arrive to
\begin{equation}
    R_{sh}=r_0\sqrt{\frac{A(r_0)}{D(r_0)}}\xi_{cr}\left[1-\frac{A(r_0)\,G_2(r_0)}{D(r_0)\,G_1(r_0)}{\xi_{cr}}^2\right]^{-1/2}.
    \label{eq_rsh_general}
\end{equation}
Finally, if we take $r_0\to\infty$, we can use that
\begin{align}
    &\lim_{r\to\infty}A(r)=1, \quad\quad D(r\to\infty)\simeq r^2,\\
    &\lim_{r\to\infty}\frac{G_2(r)}{G_1(r)}=\left\{\begin{array}{ccc}
     \frac{3}{2},  & \text{if}  &  5a^2-2c^2\neq0 \\\\
     \frac{5}{2},  & \text{if}  & 5a^2-2c^2=0
    \end{array}\right. ,\label{G1_G2_limits}
\end{align}
to find that the shadow radius for distant observers is
\begin{equation}
    R_{sh}=\xi_{cr}.
    \label{eq_rsh_distant}
\end{equation}

As discussed before, the value of $\xi_{cr}$ would be given by Eq. (\ref{eq_xi2}) with the $r_p$ solution of Eq. (\ref{eq_r_ph}) if there is a photon sphere or by Eq. (\ref{xi_throat}) for cases without photon sphere and $a>2m$.

\begin{figure}
    \centering
    \includegraphics[width=.96\linewidth]{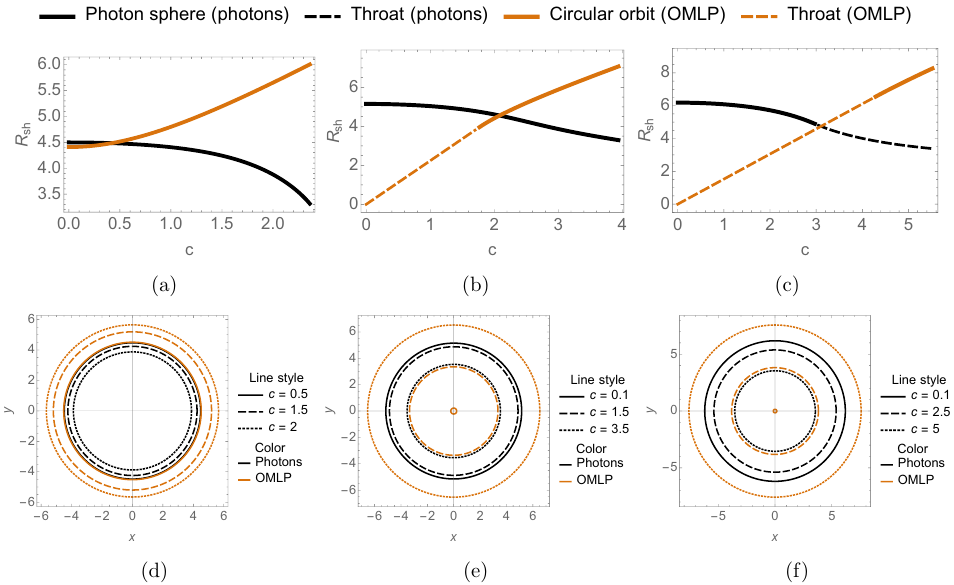}
    \begin{subfigure}{.31\linewidth}
        \phantomsubcaption
        \label{subfig:rsh_a_1_5}
    \end{subfigure}
    \begin{subfigure}{.31\linewidth}
        \phantomsubcaption
        \label{subfig:rsh_a_2_5}
    \end{subfigure}
    \begin{subfigure}{.31\linewidth}
        \phantomsubcaption
        \label{subfig:rsh_a_3_5}
    \end{subfigure}
    \begin{subfigure}{.32\linewidth}
        \phantomsubcaption
        \label{subfig:circulos_a_1_5}
    \end{subfigure}
    \begin{subfigure}{.32\linewidth}
        \phantomsubcaption
        \label{subfig:circulos_a_2_5}
    \end{subfigure}
    \begin{subfigure}{.32\linewidth}
        \phantomsubcaption
        \label{subfig:circulos_a_3_5}
    \end{subfigure}
    \caption{Top: The shadow radius $R_{sh}$ as a function of $c$ for different fixed values of $a=b$ with $m=1$. Photons that form the border could came from a photon sphere (solid line) or from the throat (dashed line). Bottom: Shadow boundaries in the observer's local sky for different values of $c$, corresponding to the same parameter values $a=b$ and $m=1$ as in the top panel: (\subref{subfig:rsh_a_1_5}) and (\subref{subfig:circulos_a_1_5}) $a=1.5$, (\subref{subfig:rsh_a_2_5}) and (\subref{subfig:circulos_a_2_5}) $a=2.5$, (\subref{subfig:rsh_a_3_5}) and (\subref{subfig:circulos_a_3_5}) $a=3.5$. The orange curves represent the shadows of other massless particles (OMLP) rather than photons. Parameter $c$ always varying from 0 to $\sqrt{5/2}\,a$.}
    \label{fig:rsh_a_cte}
\end{figure}

In Fig. \ref{fig:rsh_a_cte} we show the shadow radius as a function of $c$ for different values of fixed $a$, as well as the same contributions in the case of OMLP (whose contributions are given by Eqs. (\ref{xi_ph_sphere_OMLP}) and (\ref{xi_throat_OMLP})). The bottom panel in Fig. \ref{fig:rsh_a_cte} exhibits some shadow boundaries in the observer's local sky.

\subsection{Special case \texorpdfstring{$a=b=c$}{a=b=c}}

In this case, $G_1$ and $G_2$ are constants. Eq. (\ref{eq_r_ph}) reads
\begin{equation}
    \frac{2\,m\,r_p}{({r_p}^2+a^2)(\sqrt{{r_p}^2+a^2}-2\,m)}-\frac{2\,r_p}{{r_p}^2+a^2}=0,
\end{equation}
and we get
\begin{equation}
    \sqrt{{r_p}^2+a^2}=3m,\label{eq_photon_sphere_abc}
\end{equation}
which has solutions for $a\leq3m$. Therefore, Eq. (\ref{eq_xi2}) gives
\begin{equation}
    {\xi_{cr}}^2=18\,m^2,\label{xi_cr_abc}
\end{equation}
and the shadow radius for a distant observer, Eq. (\ref{eq_rsh_distant}), is
\begin{equation}
    R_{sh}=\xi_{cr}=3\sqrt{2}\,m,\label{r_sh_photon_sphere_abc}
\end{equation}
independent of the value of $a$, at least while $a\leq2m$. For $a>2m$, there are no more event horizons, and we have another possible value for $\xi_{cr}$, given by Eq. (\ref{xi_throat}), which now results in
\begin{equation}
    \xi_{cr}=\sqrt{\frac{2a^3}{3(a-2m)}}.\label{xi_throat_abc}
\end{equation}
Eq. (\ref{xi_throat_abc}) provides the shadow radius for $a>3m$, because there is no photon sphere in that cases (as can be seen from Eq. (\ref{eq_photon_sphere_abc})). For $2m\leq a \leq3m$ both solutions, (\ref{r_sh_photon_sphere_abc}) and (\ref{xi_throat_abc}) are possible, but the shadow radius would be given by expression (\ref{r_sh_photon_sphere_abc}) due to its smaller value.

\begin{figure}
    \centering
    \includegraphics[width=.8\linewidth]{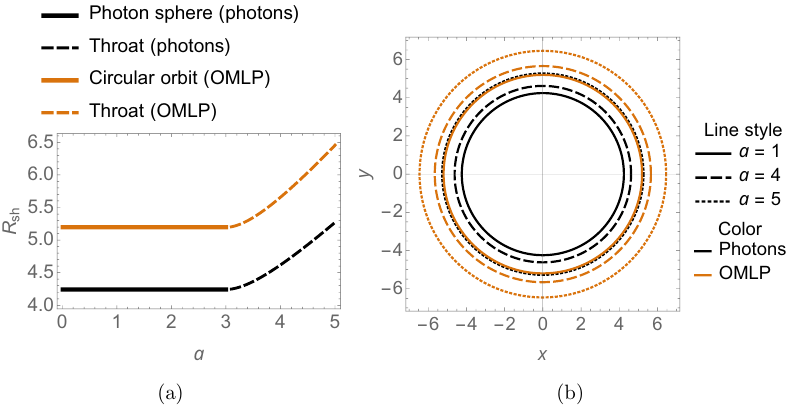}
    \begin{subfigure}{.35\linewidth}
        \phantomsubcaption
        \label{subfig:contributions_a_igual_c}
    \end{subfigure}
    \begin{subfigure}{.45\linewidth}
        \phantomsubcaption
        \label{subfig:circulos_a_igual_c}
    \end{subfigure}
    \caption{(\subref{subfig:contributions_a_igual_c}) Shadow radius $R_{sh}$ for the case $a=b=c$, $m=1$, as a function of $a$. The trace indicates the origin of photons that form the border. (\subref{subfig:circulos_a_igual_c}) Shadow boundaries in the observer's local sky for different values of $a$. The orange curves represent the shadows of other massless particles (OMLP).}
    \label{fig:rsh_a_igual_c}
\end{figure}

In summary, the shadow radius is fixed in $3\sqrt{2}m$ for $a\leq3m$ and growth follows Eq. (\ref{xi_throat_abc}) for $a>3m$ as shown in Fig. \ref{fig:rsh_a_igual_c}.

For the OMLP, Eq. (\ref{eq_r_p_OMLP}) becomes
\begin{equation}
    \sqrt{r_{p,OMLP}^2+a^2}=3m,
\end{equation}
and Eq. (\ref{xi_ph_sphere_OMLP}) reads
\begin{equation}
    \xi_{cr,OMLP}=3\sqrt{3}m,
\end{equation}
which is clearly greater than the value for photons in Eq. (\ref{r_sh_photon_sphere_abc}), as can be seen in Fig. \ref{fig:rsh_a_igual_c}.

The throat contribution for OMLP (Eq. (\ref{xi_throat_OMLP})) is
\begin{equation}
    \xi_{cr,OMLP}=\frac{a}{\sqrt{1-\frac{2m}{a}}}.
\end{equation}

\subsection{Special case \texorpdfstring{$a=b$, $c=0$}{a=b, c=0}}

\begin{figure}
    \centering
    \includegraphics[width=.8\linewidth]{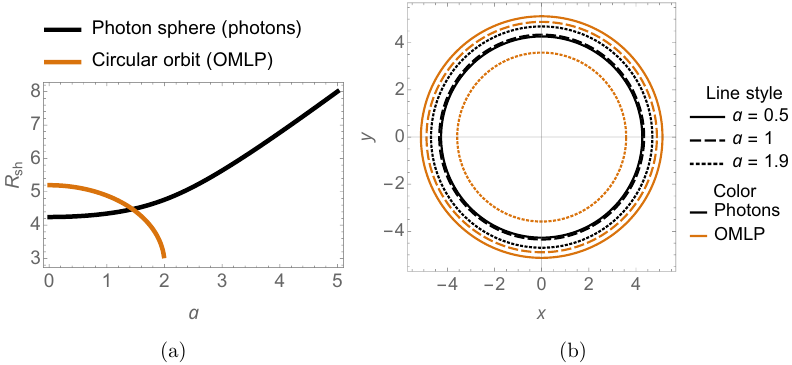}
    \begin{subfigure}{.35\linewidth}
        \phantomsubcaption
        \label{subfig:contributions_c0}
    \end{subfigure}
    \begin{subfigure}{.45\linewidth}
        \phantomsubcaption
        \label{subfig:circulos_c0}
    \end{subfigure}
    \caption{(\subref{subfig:contributions_c0}) Shadow radius $R_{sh}$ as a function of $a$ in the case $a=b$, $c=0$, $m=1$. (\subref{subfig:circulos_c0}) Shadow boundaries in the observer's local sky for different values of $a$. The orange curves represent the shadows of other massless particles (OMLP).}
    \label{fig:rsh_c0}
\end{figure}

In this case, Eq. (\ref{veff_throat}) has no solutions and only the photon sphere can contribute to the shadow, even in the absence of horizons. Eq. (\ref{eq_r_ph_explicita}) reduces to
\begin{equation}
    m[15{r_p}^4+2a^2{r_p}^2-4a^4]=\sqrt{{r_p}^2+a^2}(5{r_p}^4-2a^4), \label{eq_r_sphere_c0}
\end{equation}
which has to be solved numerically, taking care that we only want the real solution for $r_p$ which satisfies $V''_{eff}<0$ and implies a real value for $\xi_{cr}$ in Eq. (\ref{eq_xi2}). Note that for $a=0$, Eq. (\ref{eq_r_sphere_c0}) reads
\begin{equation}
    15\,m\,{r_p}^4=5{r_p}^5 \quad\longrightarrow \quad r_p=3m,
\end{equation}
and Eq. (\ref{eq_xi2}) gives
\begin{equation}
    {\xi_{cr}}^2=\frac{2{r_p}^3}{3(r_p-2m)}=18\,m^2,
\end{equation}
which coincides with Eq. (\ref{xi_cr_abc}), as we can expect due to the fact that in this limit both cases are the same. Fig. \ref{fig:rsh_c0} shows the behavior of the shadow radius as a function of $a$ in this case, as well as some shadow boundaries in the observer's local sky.

For the OMLP, Eq. (\ref{eq_r_p_OMLP}) takes the form
\begin{equation}
    \left(\sqrt{r_{p,OMLP}^2+a^2}\right)^3=3m\left(\sqrt{r_{p,OMLP}^2+a^2}\right)^2 - m\,a^2,
\end{equation}
which has no solutions for $a>2m$. Indeed, for $a>2m$, the throat contribution for OMLP (Eq. \ref{xi_throat_OMLP}) gives $\xi_{cr,OMLP}=0$, so there is no shadow for OMLP in that case.

\subsection{Special case \texorpdfstring{$a=b$, $2c^2=5a^2$}{a=b, 2c²=5a²}}

\begin{figure}
    \centering
    \includegraphics[width=.8\linewidth]{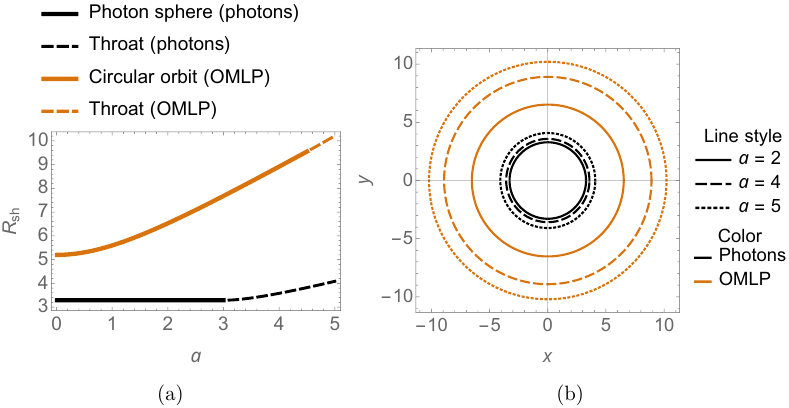}
    \begin{subfigure}{.35\linewidth}
        \phantomsubcaption
        \label{subfig:contributions_c2_5_2_a2}
    \end{subfigure}
    \begin{subfigure}{.45\linewidth}
        \phantomsubcaption
        \label{subfig:circulos_c2_5_2_a2}
    \end{subfigure}
    \caption{(\subref{subfig:contributions_c2_5_2_a2}) Shadow radius $R_{sh}$ as a function of $a$ in the case $a=b$, $2c^2=5a^2$, $m=1$. The trace indicates the origin of photons that form the border. (\subref{subfig:circulos_c2_5_2_a2}) Shadow boundaries in the observer's local sky for different values of $a$. The orange curves represent the shadows of other massless particles (OMLP).}
    \label{fig:rsh_c2_5_2_a2}
\end{figure}

In this case, $G_1(r)$ and $G_2(r)$ adopt the simpler forms (\ref{G1G2_c2_5_2_a2}) and Eq. (\ref{eq_r_ph}) reads
\begin{equation}
    \frac{2\,m\,r_p}{({r_p}^2+a^2)(\sqrt{{r_p}^2+a^2}-2\,m)}-\frac{2\,r_p}{{r_p}^2+c^2}=\frac{2\,r_p}{{r_p}^2+a^2}-\frac{2\,r_p}{{r_p}^2+c^2}.
\end{equation}
Therefore, as in the case $a=b=c$, we have
\begin{equation}
    \sqrt{{r_p}^2+a^2}=3m,
\end{equation}
and, Eq. (\ref{eq_xi2}) leads to
\begin{equation}
    {\xi_{cr}}^2=\frac{54}{5}m^2.\label{xi_ph_2c5a}
\end{equation}
Eq. (\ref{xi_ph_2c5a}) is only valid for $a<3m$ and we know that this has to be the square of the shadow radius for distant observers for $a<2m$, when there are no horizons. For $a>2m$, Eq. (\ref{xi_throat}) reduces to
\begin{equation}
    {\xi_{cr}}^2=\frac{2a^3}{5(a-2m)},
\end{equation}
which will be the square of the shadow radius for $a>3m$, but not for $2m\leq a\leq3m$ because Eq. (\ref{xi_ph_2c5a}) gives a smaller value. Fig. \ref{fig:rsh_c2_5_2_a2} shows the behavior of the shadow radius as a function of $a$ in this case and some shadow boundaries in the observer's local sky.

For the OMLP, this case does not represent any particular limit, and the contributions are simply obtained through Eqs. (\ref{xi_ph_sphere_OMLP}) and (\ref{xi_throat_OMLP}).

\section{Summary and discussion}\label{sec:summary}

In this paper, we have studied a spherically symmetric generalization of the Simpson–Visser spacetime within the framework of NLED, with the aim of characterizing the shadow of the corresponding compact object. To this end, we have derived the effective metric governing photon propagation from the NLED Lagrangian and have analyzed the null geodesics associated with this metric. This analysis allowed us to characterize the resulting shadows, which can be originated by photons coming from the photon sphere, when such a structure exists, or by photons coming from the throat.

In addition, we have developed a general procedure for determining the shadows in a broad class of NLED spacetimes. In particular, the general expression for the shadow radius (\ref{eq_rsh_general}), as well as its counterpart for distant observers (\ref{eq_rsh_distant}), with $\xi_{cr}$ determined by either (\ref{eq_xi2}) or (\ref{xi_throat}), can be written in terms of the metric functions $A(r)$ and $D(r)$ appearing in the spacetime metric, and $G_1(r)$ and $G_2(r)$ appearing in the effective metric. These expressions are valid provided that the spacetime and effective metrics can be written in the forms given by (\ref{background_metric}), with $A(r)=B(r)$, and (\ref{g_eff_simple}), respectively. This applies to static and spherically symmetric spacetimes in theories described by a one-parameter NLED Lagrangian $L(F)$ that depends only on the electromagnetic invariant $F$. In this framework, the effective metric is given by (\ref{eq:effective_metric_L_F}) and effects such as birrefringence, which may arise in more general theories described by a two-parameter NLED Lagrangian $L(F,G)$ \cite{Novello2000}, are not present. For an electric monopole, as in the present case, the effective metric takes the form (\ref{componentes_g_eff_gral}), which can be readily cast in the form of Eq. (\ref{g_eff_simple}). The case of a magnetic monopole, where the only nonzero components of $F_{\mu\nu}$ are $F_{\theta\varphi}=-F_{\varphi\theta}$, can be brought to a similar form in an analogous way.

We have also consider the consistency conditions imposed by the NLED framework. An analysis of the NLED Lagrangian allowed us to constrain the range of allowed model parameters by imposing the unitarity condition. The analysis also revealed that our spacetime does not satisfy the causality condition. This violation of causality is not entirely unexpected since wormholes in general and the Simpson-Visser black bounce in particular violate energy conditions \cite{Simpson-Visser2019}. In fact, causality in NLED requires the fulfillment of both the dominant and strong energy conditions \cite{Russo2024}.

Finally, the comparison between the shadows cast by photons and those associated with OMLP, which follow null geodesics of the spacetime metric, reveals pronounced differences, not only in their sizes but also in how they vary with the model parameters. These results highlight the importance of accounting for the effective geometry when studying the optical properties of compact objects in the context of NLED.

\section*{Acknowledgments}

This work has been supported by CONICET.

\end{document}